\documentclass[aps,prl,twocolumn,superscriptaddress,showpacs=false]{revtex4-2}
\usepackage{amsmath,amssymb,graphicx,bm}
\newcommand{\Nm}{N}
\begin{document}

\title{Topological charge of a quantum skyrmion as the vorticity of a magnon condensate}
\author{Ricardo L. Silva}
\email{ricardo.l.silva@ufes.br}
\affiliation{Departamento de Ci\^encias Naturais, Universidade Federal do Esp\'irito Santo, S\~ao Mateus, ES 29932-540, Brazil}
\author{Rodrigo C. Silva}
\affiliation{Departamento de Ci\^encias Naturais, Universidade Federal do Esp\'irito Santo, S\~ao Mateus, ES 29932-540, Brazil}
\author{Afranio R. Pereira}
\affiliation{Departamento de F\'isica, Universidade Federal de Vi\c cosa, Vi\c cosa, MG 36570-900, Brazil}
\date{\today}

\begin{abstract}
The topological charge of a skyrmion is not defined for spin $1/2$. We show that it survives as an integer, the vorticity of a magnon condensate. In the spin-$1/2$ triangular ferromagnet with scalar chirality, solved at fixed magnon number, each skyrmion has a reversed core and one natural orbital that holds several magnons and whose phase winds $Q=1$, 2, or 3 times. The double skyrmion, $Q=2$, is the most bound, $40\%$ more than its classical counterpart, and two of them form a molecule with a single condensate. Above $\gamma/J=4.7$ magnon pairs replace skyrmions.
\end{abstract}
\maketitle

\emph{Introduction.}---%
A skyrmion crystal appears in a magnet just below its saturation field. Seen from the saturated side, the field at which it appears is the field at which the first bound state of magnons costs no energy. In a spin-$1/2$ magnet this bound state is a quantum object made of a small integer number of flipped spins~\cite{Lohani2019}, and the question of what a skyrmion is at this scale has no classical answer: the local spin length is not fixed, and the classical topological charge is not defined~\cite{Sotnikov2021,Siegl2022,Haller2022}. The measures used so far are correlators of two and three spins, which are not quantized~\cite{Lohani2019,Sotnikov2021,Petrovic2024}, or the lattice charge of the local moments $\langle\bm S_i\rangle$~\cite{Gauyacq2019,Siegl2022,KumarPradhanDestab2026,SanchezGalan2026}, which are collinear at fixed $S^z_{\rm tot}$.

Dahlbom \emph{et al.}~\cite{Dahlbom2026} showed that ring exchange in a topological Wigner crystal~\cite{Joy2025} gives a ferromagnetic Heisenberg model with a three-spin term proportional to the scalar chirality, and that the classical model has a crystal of charge-two skyrmions near saturation. They asked whether this crystal has a quantum counterpart. The same Hamiltonian describes a Wigner crystal in a perpendicular magnetic field~\cite{OkamotoKawaji1998,HirashimaKubo2001}. It was fitted to the transport of a Si inversion layer~\cite{OkamotoKawaji1998}, and the stability of its ferromagnetic state was examined against single magnons only~\cite{HirashimaKubo2001}. For two magnons the chiral term binds a pair with a definite sense of relative rotation~\cite{RudnerPenc2026}. With four-spin exchange and no chirality the saturated state gives way to bound pairs~\cite{MomoiShannon2005}. The classical model in zero field has a crystal of charge-two skyrmions for $\gamma/J>\sqrt3$~\cite{Bocquet2026}. What the bound states of more than two magnons are for spin $1/2$, and whether they are skyrmions, is not known.

Here we solve the spin-$1/2$ model in sectors of up to 28 magnons. We find three families of bound states, the skyrmions of the model, and identify each one by an integer built from two-point correlations, the winding number of the phase of the macroscopically occupied orbital of its one-magnon density matrix. The family with $Q=2$ has the lowest energy per magnon, so the instability of the saturated state is toward double skyrmions, as in the classical model. Quantum fluctuations do not change this ordering; they change the scale. Two double skyrmions bind into a molecule with a single condensate, and above $\gamma/J\simeq4.7$ the bound state of lowest energy per magnon is a pair of magnons.

\emph{Model and method.}---%
The Hamiltonian is
\begin{equation}
H=-J\sum_{\langle ij\rangle}\bm S_i\!\cdot\!\bm S_j-\gamma\sum_{\triangle}\bm S_i\!\cdot\!(\bm S_j\times\bm S_k),
\label{eq:H}
\end{equation}
with $S=1/2$, $J=1$, and the second sum over all elementary triangles of the triangular lattice with sites taken counterclockwise. $H$ conserves $S^z_{\rm tot}$, and we work at fixed number $\Nm$ of flipped spins with respect to the saturated state. For one magnon the chiral term cancels, the magnon band has its minimum at zero energy, and $E(\Nm)/\Nm$, measured from the saturated state, is minus the field at which an $\Nm$-magnon droplet becomes stable. Below the field $h_{\rm sat}=-\min_{\Nm}E(\Nm)/\Nm$ a single skyrmion has negative energy. Skyrmions attract, and the saturation field of the crystal lies above $h_{\rm sat}$.

We use discs of radius $r_0=4.6$, $5.5$, and $6.6$ lattice spacings (85, 109, and 163 sites) embedded in a frozen saturated background, which acts on the boundary sites through the bonds and triangles that leave the disc. Ground states are obtained by DMRG~\cite{White1992,itensor} with U(1) symmetry and bond dimension $\chi=400$, and up to 1000 for the main states, from two initial states. The energies quoted are for the 163-site disc and change by less than $6\times10^{-4}J$ when $\chi$ is doubled (Table~\ref{tab:conv}). The code reproduces exact diagonalization on the 31-site disc~\cite{SM}.

\begin{figure}[t]
\includegraphics[width=\columnwidth]{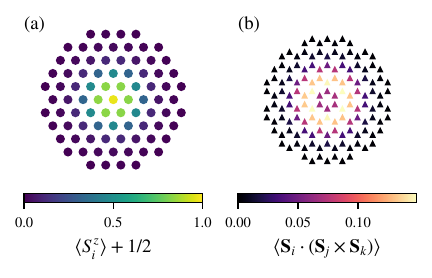}
\caption{The double skyrmion ($Q=2$) with $\Nm=13$ magnons at $\gamma/J=2.75$ (DMRG, 163-site disc; the 85 central sites are shown). (a) Density of flipped spins, $\langle S^z_i\rangle+1/2$. (b) Scalar chirality $\langle\bm S_i\!\cdot\!(\bm S_j\times\bm S_k)\rangle$ on each elementary triangle; its sum over the disc is $1.58\pi$.}
\label{fig:model}
\end{figure}

\begin{figure}[t]
\includegraphics[width=\columnwidth]{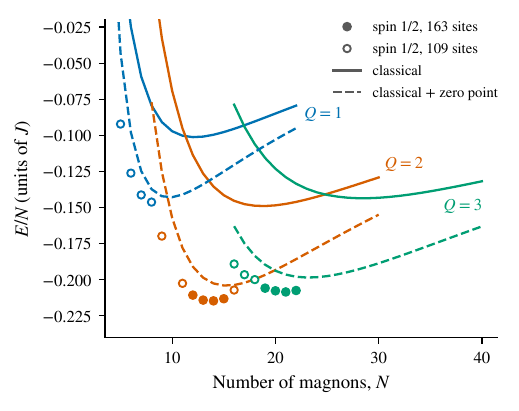}
\caption{Energy per magnon of skyrmions with charge $Q=1$, 2, and 3 at $\gamma/J=2.75$. Symbols: spin-$1/2$ DMRG on the 163-site disc (filled) and on the 109-site disc (open). Solid lines: classical vectors of length $1/2$ on a 211-site disc. Dashed lines: classical energy plus the harmonic zero-point energy.}
\label{fig:EN}
\end{figure}

\emph{Skyrmions of charge one, two, and three.}---%
The bound states are compact, with a core of flipped spins (Fig.~\ref{fig:model}). Figure~\ref{fig:EN} shows their energy per magnon at $\gamma=2.75$. The energies fall on three branches. Each branch has a minimum at a finite $\Nm^{*}$: the bound state has a natural size, and adding or removing a magnon costs energy, $E(15)+E(13)-2E(14)=0.029J$ on the lowest branch. The lowest branch has its minimum at $\Nm=14$, $E/\Nm=-0.2146$; the next one at $\Nm=21$, $E/\Nm=-0.2084$. The third branch is the ground state only for small droplets: $E/\Nm=-0.0922$, $-0.1261$, $-0.1412$, and $-0.1462$ for $\Nm=5$ to 8 on the 109-site disc, and at $\Nm=9$ the ground state is on the lowest branch.
The gap between the two lowest branches is $0.006J$ per magnon, $3\%$ of the binding energy and ten times the change of either energy when $\chi$ is doubled (Table~\ref{tab:conv}). At $\gamma=3.0$ the order is the same: the $Q=3$ minimum is $-0.3056$ at $\Nm=17$, against $-0.3122$ at $\Nm=12$ for $Q=2$.

\begin{figure}[t]
\includegraphics[width=\columnwidth]{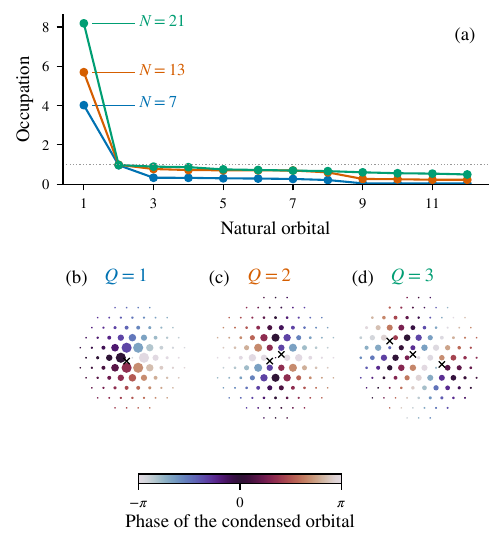}
\caption{Natural orbitals of the magnons at $\gamma/J=2.75$. (a) The twelve largest eigenvalues of $C_{ij}=\langle S^+_iS^-_j\rangle$ for $\Nm=7$ (85-site disc), 13, and 21 (163-site disc); the dotted line marks occupation one. (b)--(d) The most occupied orbital: the area of each marker is proportional to $|\phi_i|^2$ and its color is the phase of $\phi_i$. Crosses mark the elementary triangles around which the phase winds once. The phase winds $Q=1$, 2, and 3 times around the skyrmion; in (d) the three vortices lie along the long axis.}
\label{fig:orb}
\end{figure}

To identify the branches we use the one-magnon density matrix $C_{ij}=\langle S^+_iS^-_j\rangle$, whose trace is $\Nm$. For $i\neq j$ it is the transverse spin correlation $\langle S^x_iS^x_j+S^y_iS^y_j\rangle+i\langle S^y_iS^x_j-S^x_iS^y_j\rangle$. Its eigenvectors are the natural orbitals of the magnons and its eigenvalues their occupations~\cite{PenroseOnsager1956}. In every skyrmion one orbital has an occupation several times larger than any other (Fig.~\ref{fig:orb}). The condensed orbital lives on the wall of the skyrmion, with occupations $4.0$ ($\Nm=7$), $5.7$ ($\Nm=13$), and $8.2$ ($\Nm=21$) in the three branches. Its phase, followed along a closed path of nearest-neighbor bonds around the skyrmion, winds an integer number of times: once, twice, and three times. We define this winding number as the charge $Q$ of the skyrmion. For a classical skyrmion the transverse spin is $S\sin\theta\,e^{iQ\alpha}$, with $\theta$ the polar angle of the spin and $\alpha$ the azimuth of the site: its phase winds $Q$ times around the core, and this winding equals the topological charge when the core is reversed. The condensed orbital plays the role of the transverse spin in a state of fixed magnon number. The remaining magnons fill the core: the density of flipped spins on the central site is $0.95$, $0.97$, and $0.92$ in the three states. A vortex of a dilute magnon condensate has an empty core and covers no net solid angle~\cite{KamiyaBatista2013}. Here the core is reversed, and the droplet is a skyrmion, like the coreless vortex of a two-component condensate~\cite{Kasamatsu2005}. The scalar chirality sits on the wall (Fig.~\ref{fig:model}).

For $Q=1$ and 2 the skyrmion is round, the winding is the same on every hexagonal path around the center, and the condensed orbital has angular momentum $l=-Q$ (mod 6) under the $60^\circ$ rotation of the disc. The $Q=3$ skyrmion is elongated. The winding is 1 on the hexagonal paths of side 1 and 2 around the center, 2 on the path of side 3, and 3 on those of side 4 and 5: one vortex of the condensate is at the center and the other two are $2.1$ and $2.9$ lattice spacings away on opposite sides, along the long axis [Fig.~\ref{fig:orb}(d)]. The stable classical state of charge 3 has the same elongated shape, and the round one is a saddle point.
A superfluid vortex with several quanta of circulation has a kinetic energy that grows as the square of the circulation, and it splits into singly quantized vortices unless a pinning potential holds it~\cite{Shin2004}. In the skyrmions the reversed core holds two quanta at its center and not three.
The total scalar chirality divided by $\pi$ is $0.78$, $1.58$, and $2.41$ for these three states. It grows with $Q$ and is not quantized, for quantum or for classical spins on the lattice; the winding of the condensate is an integer.

\begin{figure}[t]
\includegraphics[width=\columnwidth]{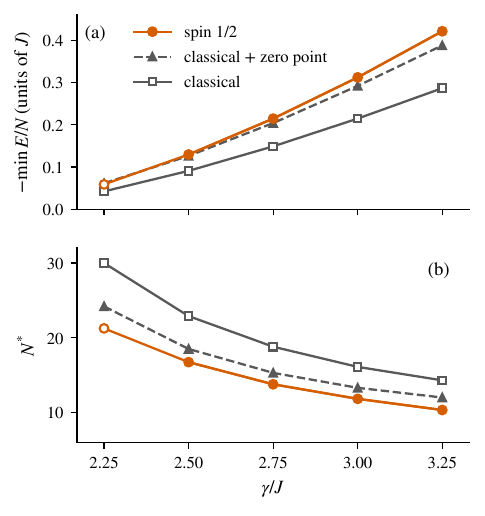}
\caption{(a) Saturation field per magnon, $-\min E/\Nm$, and (b) natural size $\Nm^{*}$ of the double skyrmion as functions of $\gamma/J$, for spin $1/2$ (DMRG, 163 sites), for classical vectors (211 sites), and for classical vectors with the harmonic zero-point energy. At $\gamma/J=2.25$ (open symbols) the $Q=2$ branch was followed up to $\Nm=20$ only: the energy is that of $\Nm=20$, and $\Nm^{*}$ is extrapolated from $\Nm=18$, 19, and 20.}
\label{fig:gamma}
\end{figure}

\emph{Comparison with classical spins.}---%
We repeat the calculation for classical vectors of length $S=1/2$ in the same geometry, minimizing the energy at fixed $\Nm$ in each sector of the lattice topological charge (lines in Fig.~\ref{fig:EN}). The classical skyrmions have a natural size, and the order of the charges is the same: $Q=2$ is the most bound. The quantum skyrmion is more bound and smaller. At $\gamma=2.75$ the classical $Q=2$ minimum is $E/\Nm=-0.149$ at $\Nm^{*}=18.8$, against $-0.2146$ at $\Nm^{*}=13.8$ for spin $1/2$. The ratio of the binding energies is $1.43$, $1.44$, $1.45$, and $1.47$ for $\gamma=2.5$, $2.75$, $3.0$, and $3.25$, and the ratio of the sizes stays between $0.72$ and $0.73$ (Fig.~\ref{fig:gamma}). Similar ratios hold for $Q=3$ at $\gamma=2.75$: the classical minimum is $-0.1436$ at $\Nm^{*}=28.5$, against $-0.2084$ at $\Nm=21$. Toward small $\gamma$ the skyrmions grow and the binding energy vanishes quadratically: $(-E/\Nm^{*})^{1/2}$ is linear in $\gamma$ and extrapolates to zero at $\gamma/J=1.7$ for classical vectors and for spin $1/2$, the threshold $\sqrt3$ of the continuum theory~\cite{Bocquet2026}.

The difference is the zero-point motion of spin waves on the skyrmion~\cite{Antonio07}. We expand $H-\lambda\Nm$ to quadratic order in Holstein--Primakoff bosons around each classical state, with $\lambda$ the Lagrange multiplier that fixes $\Nm$, and add the zero-point energy to the classical energy (dashed lines). The corrected minimum is $-0.126$, $-0.204$, $-0.292$, and $-0.388$ for $\gamma=2.5$ to $3.25$, i.e., $91\%$, $84\%$, $79\%$, and $75\%$ of the difference between the classical and the spin-$1/2$ values. The fraction decreases as the skyrmion becomes smaller and more strongly bound. The correction moves the minimum to smaller $\Nm$, by about two thirds of the observed shift. On a 31-site disc, where exact diagonalization is available, the same correction gives $72$--$79\%$ of the difference between the classical and the exact energies. Zero-point motion of spin waves is the mechanism of the extra binding; the remainder is beyond harmonic order.

\begin{figure}[t]
\includegraphics[width=\columnwidth]{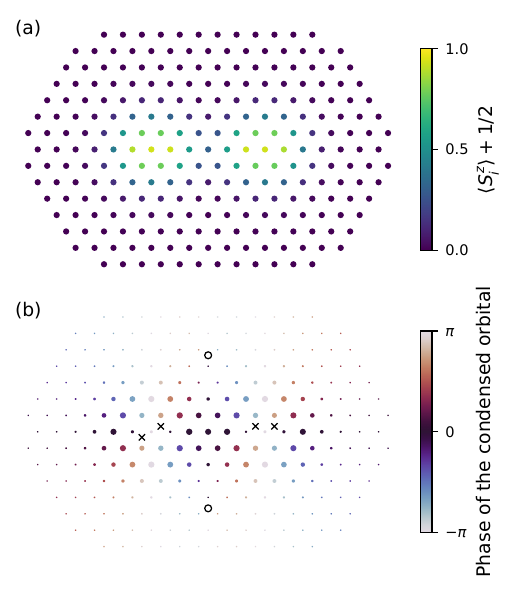}
\caption{Molecule of two double skyrmions: 28 magnons at $\gamma/J=2.75$ on a flake of 253 sites (DMRG, $\chi=800$). (a) Density of flipped spins. (b) The condensed orbital, with occupation $10.6$: the area of each marker is proportional to $|\phi_i|^2$ and its color is the phase of $\phi_i$. Crosses mark the elementary triangles around which the phase winds once, and open circles those around which it winds once in the opposite sense.}
\label{fig:mol}
\end{figure}

\emph{Skyrmion molecule.}---%
Two double skyrmions attract. On a flake made of two overlapping discs, 28 magnons form two skyrmions of 14 magnons each, $5.9$ lattice spacings apart, with an energy $0.057J$ below twice that of one skyrmion on the same flake ($\chi=800$; the binding energy changes by $3\%$ when $\chi$ is doubled). The state has a single condensed orbital, with occupation $10.6$ and equal weight on the two skyrmions. Its phase winds twice around each core (Fig.~\ref{fig:mol}), and on each skyrmion the orbital overlaps $95\%$ with the condensed orbital of an isolated skyrmion. Two antivortices sit on the midline, $4.0$ lattice spacings from the axis, where the density of the orbital is $10^{-3}$ of its maximum, and far from the molecule the phase winds twice: the orbital is the in-phase sum of the orbitals of the two skyrmions. The next orbital has occupation $1.1$ and opposite signs on the two skyrmions. The two skyrmions form a molecule bound by a shared condensate. Two quantum skyrmions also bind in the frustrated $J_1$--$J_2$ ferromagnet, where they form a magnon Josephson junction \cite{SilvaMolecule2026}.
Classical vectors give the same picture. Two classical skyrmions bind with $0.065J$ at a distance of $7.2$, and clusters of three, four, and seven have an energy per magnon $0.0026J$, $0.0031J$, and $0.0041J$ below that of one, each skyrmion keeping its charge and its 19 magnons. The cluster of seven has the charge density, $0.043$ per site, and the magnetization, $19\%$ of saturation, of the double-skyrmion crystal found just below saturation in Ref.~\cite{Dahlbom2026}, whose chiral coupling is $\gamma/2J$ in our units, and the field $h_{\rm sat}$ of one classical skyrmion is within $10\%$ of the saturation field of that crystal. The crystal is a close packing of double skyrmions, and their attraction makes the saturation transition first order~\cite{Dahlbom2026}.

\emph{Pairs at large $\gamma$.}---%
The skyrmions are not the only bound states. Two magnons bind in the channel of relative angular momentum 2 selected by the chirality~\cite{RudnerPenc2026}. For Eq.~(\ref{eq:H}) the two-magnon problem has its lowest state at zero total momentum, bound for $\gamma/J>3.17$, with energy $-1.285$, $-4.609$, and $-11.444$ at $\gamma/J=4$, 6, and 10. DMRG on the 109-site disc gives $-1.203$, $-4.487$, and $-11.236$. At $\gamma/J=4$ and $4.5$ the most bound state is a skyrmion, with $E/\Nm=-0.800$ at $\Nm=8$ and $-1.085$ at $\Nm=7$, against $-0.643$ and $-1.050$ per magnon for the pair. At $\gamma/J=5$ the pair has $-1.465$ per magnon and the most bound skyrmion, with $Q=3$ and $\Nm=9$, has $-1.407$. At $\gamma/J=6$ the energies for $\Nm=4$, 6, and 8 lie above those of two, three, and four separate pairs. The saturated state is unstable to skyrmions from $\gamma/J=\sqrt3$ to $4.7$, and to pairs above it, as it is with four-spin exchange~\cite{MomoiShannon2005}.

\emph{Where to find it.}---%
Equation~(\ref{eq:H}) is the exchange Hamiltonian of a Wigner crystal in a band with Berry curvature~\cite{Joy2025,Dahlbom2026}: the three-particle ring exchange acquires a phase, whose cosine enters $J$ and whose sine gives $\gamma$. A perpendicular magnetic field $B$ gives the same phases~\cite{OkamotoKawaji1998,HirashimaKubo2001,Bernu2001,Kim2025}. The exchange of $n$ particles acquires the Aharonov--Bohm phase $\varphi_n=\pi a_n/\nu$, with $\nu$ the Landau filling factor and $a_n$ the area of the path in units of the triangle area, and $J=4(J_3\cos\varphi_3-J_2\cos\varphi_2)$, $\gamma=4J_3\sin\varphi_3$, with $J_2$ and $J_3$ the two- and three-particle exchange frequencies. The field sweeps $\gamma/J$ in a single sample: with increasing field the saturated state becomes unstable first to skyrmions and then to bound states without a condensate, which are pairs for Eq.~(\ref{eq:H}). Four-particle exchange adds chiral terms of the opposite sign, $\gamma_{\rm eff}=4J_3\sin\varphi_3-12J_4\sin\varphi_4$ in the continuum limit, and lowers the nearest-neighbor coupling by $5J_4\cos\varphi_4$~\cite{OkamotoKawaji1998}. It narrows the skyrmion window and keeps the sequence. In the clean crystal $J_4=0.46$--$0.66\,J_3$~\cite{Bernu2001}.

The exchange frequencies were fitted to the transport of a Si inversion layer at $r_s\simeq8$~\cite{OkamotoKawaji1998}, where the real spins are polarized and the valley pseudospin takes the place of the spin: $J_3=0.30$~K, $J_2=0.15$~K, and $J_4=0.03$~K. With the full Hamiltonian~\cite{SM} and these values the classical double skyrmion is bound above $1.0$~T and the magnon pair, solved exactly, above $1.11$~T; the pair has $0.15$~K per magnon at $1.23$~T and $0.30$~K at $1.32$~T. At $1.13$~T, DMRG with the full Hamiltonian gives a double skyrmion of 10 magnons, with a condensed orbital of occupation $2.9$, a reversed core, and winding 2, bound by $0.040$~K per magnon, against $0.025$~K for the pair; at $1.18$~T the states of lowest energy have no reversed core. The fit does not fix $J_4$, and a smaller $J_4$ gives a larger binding energy. Skyrmions or pairs are the ground state when the valley splitting, which plays the role of the Zeeman energy and is set by gate voltages~\cite{Takashina2006}, is below their binding energy per magnon.

\emph{Conclusion.}---%
The skyrmions of the spin-$1/2$ ferromagnet with scalar chirality are bound states of a definite number of magnons. Each one is a reversed core surrounded by a condensate of magnons in a single orbital whose phase winds $Q$ times, and the double skyrmion, $Q=2$, is the most bound. Zero-point motion makes it $40\%$ more bound and $30\%$ smaller than its classical counterpart for $\gamma=2.5$--$3.25$, without changing the order of the charges. Two double skyrmions bind with $0.057J$ at six lattice spacings and share one condensed orbital; this attraction is the microscopic origin of the first-order saturation of the classical model. Above $\gamma/J=4.7$ pairs of magnons are more bound than skyrmions. The winding of the condensed orbital is an integer-valued definition of the skyrmion charge that uses only two-point correlations and applies where the classical charge does not.
In a Wigner crystal a perpendicular field sweeps the model from skyrmions to bound states without a condensate in a single sample. With the exchange constants fitted to a Si inversion layer this happens between $1.0$ and $1.3$~T, with binding energies of $0.04$ to $0.3$~K per magnon.

\begin{acknowledgments}
The calculations were carried out on the authors' own equipment. The DMRG calculations used the ITensor library~\cite{itensor}. A.~R.~P. thanks INCT/CNPq -- Spintr\^onica e Nanoestruturas Magn\'eticas Avan\c{c}adas (INCT-SpinNanoMag) and Rede Mineira de Nanomagnetismo/FAPEMIG. This work was supported by the Brazilian agencies CNPq, FAPEMIG, CAPES and FAPES.
\end{acknowledgments}

\emph{Data availability.}---The data that support the findings of this Letter are available from the corresponding author upon reasonable request.

\bibliography{refs,refs_jgamma}

\appendix
\section*{End Matter}
\begin{table}[h]
\caption{Convergence of $E/\Nm$ at the minimum of the $Q=2$ and $Q=3$ branches with the number of sites of the disc and with the bond dimension $\chi$.}
\label{tab:conv}
\begin{ruledtabular}
\begin{tabular}{cccccc}
 & & & 109 sites & 163 sites & 163 sites \\
$\gamma/J$ & $\Nm$ & $Q$ & $\chi=400$ & $\chi=400$ & $\chi=800$ \\
\hline
2.75 & 13 & 2 & $-0.21227$ & $-0.21400$ & $-0.21407$ \\
2.75 & 14 & 2 & $-0.21230$ & $-0.21453$ & $-0.21461$ \\
2.75 & 20 & 3 & $-0.20171$ & $-0.20703$ & $-0.20763$ \\
2.75 & 21 & 3 & $-0.20151$ & $-0.20815$ & $-0.20844$ \\
3.0 & 12 & 2 & $-0.31097$ & $-0.31211$ & $-0.31219$ \\
3.0 & 17 & 3 & $-0.30191$ & $-0.30514$ & $-0.30560$ \\
\end{tabular}
\end{ruledtabular}
\end{table}

\end{document}